\documentclass[11pt,letterpaper]{article}
\usepackage[T1]{fontenc}
\usepackage{lmodern}
\usepackage[margin=1in]{geometry}
\PassOptionsToPackage{capitalise,nameinlink,noabbrev}{cleveref}
\let\textcaronaccent\v
\usepackage{latex_helpers/preamble}
\let\mathvectorv\v
\DeclareRobustCommand{\v}{\ifmmode\mathvectorv\else\expandafter\textcaronaccent\fi}
\usepackage{mathtools}
\usepackage{microtype,booktabs,enumitem,needspace}
\usepackage[
  backend=biber,style=alphabetic,sorting=nyt,
  maxbibnames=99,maxalphanames=4,minalphanames=3,
  date=year,isbn=false
]{biblatex}
\DeclareSourcemap{
  \maps[datatype=bibtex]{
    \map{
      \step[fieldset=urldate,null]
      \step[fieldset=month,null]
      \step[fieldset=day,null]
      \step[fieldset=language,null]
    }
    \map{
      \step[fieldsource=doi,final]
      \step[fieldsource=note,
        match=\regexp{\A\\href\{https?://doi\.org/[^{}]+\}\{\\nolinkurl\{doi:[^{}]+\}\}\z},final]
      \step[fieldset=note,null]
    }
    \map{
      \step[fieldsource=url,final]
      \step[fieldsource=note,match=\regexp{\s*\\url\{[^{}]+\}},replace={}]
    }
  }
}
\AtEveryBibitem{
  \iffieldundef{doi}
    {\iffieldundef{eprint}{}{\clearfield{url}}}
    {\clearfield{url}\clearfield{eprint}}
}
\ifcsname assumption\endcsname\else
  \theoremstyle{definition}
  
\fi
\theoremstyle{plain}
\crefname{assumption}{Assumption}{Assumptions}
\Crefname{assumption}{Assumption}{Assumptions}

\DeclareMathOperator{\minrank}{minrank}
\DeclareMathOperator{\row}{row}
\DeclareMathOperator{\dom}{dom}

\newcommand{\Nq}{N_q}
\newcommand{\qbinom}[2]{\genfrac{[}{]}{0pt}{}{#1}{#2}_q}
\newcommand{\join}{\mathbin{\boxplus}}

\newcommand{\RelationJoin}{\mathsf{Join}}
\newcommand{\Inconclusive}{\textnormal{\textsc{Inconclusive}}}
\crefname{thm}{Theorem}{Theorems}
\Crefname{thm}{Theorem}{Theorems}
\crefname{lem}{Lemma}{Lemmas}
\Crefname{lem}{Lemma}{Lemmas}
\crefname{prop}{Proposition}{Propositions}
\Crefname{prop}{Proposition}{Propositions}
\crefname{cor}{Corollary}{Corollaries}
\Crefname{cor}{Corollary}{Corollaries}
\crefname{rem}{Remark}{Remarks}
\Crefname{rem}{Remark}{Remarks}
\setlist{nosep,leftmargin=1.5em}
\SetAlgoVlined
\DontPrintSemicolon
\SetKw{Return}{return}
\SetKw{Continue}{continue}
\SetAlFnt{\normalsize}
\SetAlCapFnt{\normalsize\bfseries}
\SetAlCapNameFnt{\normalsize\bfseries}
\SetAlgoSkip{medskip}
\hypersetup{pdftitle={
Efficient Algorithms for Minrank and Index Coding for Low-Treewidth Graphs
},pdfauthor={Shlomo A. Perles and Omri Weinstein}}

\title{Efficient Algorithms for Minrank and Index Coding for Low-Treewidth Graphs}
\author{Shlomo A. Perles\thanks{Research supported by ERC Starting Grant CODY 101039914 and ISF grant 3011005535.\newline\texttt{shlomo.perles@mail.huji.ac.il}}\\
The Hebrew University of Jerusalem
\and Omri Weinstein\thanks{Supported by ERC Starting Grant CODY 101039914 and ISF grant 3011005535.\newline\texttt{omriwe@cs.huji.ac.il}}\\
The Hebrew University of Jerusalem}
\date{}

\begin{document}
\hypersetup{pageanchor=false}
\begin{titlepage}
\maketitle
\begin{abstract}
\normalsize

We present a deterministic algorithm that computes the \emph{minrank} 
of a graph $G$ over a fixed finite field $\F_q$ in $q^{(w+1)^2}\poly(n)$ time, where $w$ is the \emph{treewidth} of $G$.
For tree-like graphs ($w=\poly\log n$), this yields the first quasipolynomial-time algorithm for 
computing the minrank and hence minimum-length \emph{scalar linear index code} for the underlying broadcast network. The same running time holds for a width-$w$ tree decomposition of the complement $\overline G$.

Our algorithm recursively stitches together partial matrix assignments across graph separators. To combine these assignments efficiently, the algorithm uses an algebraic analogue of the M\"obius transform, developed by the authors in concurrent work~\cite{PW26-arxiv} for accelerating the \emph{subspace summation} problem and its inverse. For the complement, a separate compression of vector assignments improves standard treewidth dynamic programming.

\end{abstract}

\end{titlepage}
\setcounter{page}{2}
\hypersetup{pageanchor=true}

\section{Introduction}\label{sec:intro}
The \emph{minrank} of a graph $G$ over $\F_2$ is the minimum rank of a matrix $M$ that can be obtained from the adjacency matrix of $G$ by switching some nonzero entries to zeros (i.e., deleting edges) and then setting all diagonal entries to one. More generally, 
let $G$ be a simple graph on $[n]=\{1,\ldots,n\}$, and let $\F_q$ be a finite field. A matrix $M\in\F_q^{n\times n}$  \emph{\textbf{fits}}  $G$ if
\[
 M_{ii}\ne0\quad(i\in[n]),\qquad
 M_{ij}=0\quad(i\ne j,\ ij\notin E(G)).
\]
The \emph{minrank} of $G$ over $\F_q$ is
\[
 \minrank_{\F_q}(G)=\min\{\rank M:M\text{ fits }G\}.
\]
Note that $M$ need not be symmetric in this definition, and that by scaling rows, we may assume w.l.o.g that $M_{ii}=1$. We henceforth call such a fitting matrix \emph{normalized}.

Haemers~\cite{Hae81} introduced the minrank quantity as an upper bound on Shannon capacity. %
A central motivation for studying the minrank of graphs is its equivalence to the (linear) \emph{index coding} problem \cite{BK98,BBJK06}: A sender wishes to \emph{broadcast} over a noiseless channel an $n$-symbol string $x \in \mathbb{F}^n$ to a group of $n$ receivers, each equipped with some \emph{side information}, namely, a subvector $x_{K_i}$ of $x$ indexed by a subset $K_i \subseteq [n]\setminus\{i\}$. The index coding problem asks what is the minimum length $m$
of a broadcast message that allows each receiver $i$ to retrieve the $i$th symbol $x_i$, given his side-
information $x_{K_i}$ and the broadcasted message. The side information of the receivers can be naturally represented 
by a directed graph $G$, in which receiver $i$ observes the symbols indexed by $K_i := \{j : (i,j) \in E(G)\}$ (the \emph{knowledge graph}). A canonical example is where $G$ is the complete graph (with no self-loops) on the vertex set $[n]$, i.e., each receiver observes all but his own symbol. In this
simple case, broadcasting the sum $\sum_{i=1}^n x_i$ (in $\mathbb{F}$) allows each receiver to retrieve his own symbol, hence $m=1$. The shortest scalar linear broadcast has length exactly $\minrank_{\F_q}(G)$~\cite{BBJK11} (for the elegant reduction see \cref{app:graphs}).

The index coding problem is a special case of
\emph{network coding} \cite{ACLY00} and, perhaps surprisingly,
is equivalent to it under reductions preserving coding
feasibility, even for nonlinear codes \cite{ERL12}.
Index coding also has important applications in distributed storage \cite{AK15}, number-on-forehead communication \cite{CFL83} and is related to Valiant's ``shift conjecture" \cite{Val92}. By the aforementioned reduction of \cite{BBJK11}, the (most interesting) scalar linear version of index coding boils down to computing the minrank of the underlying knowledge graph.

\paragraph{Computing Minrank}
Computing the minrank (and an optimal fitting matrix) of general graphs over any finite field is
NP-hard, even when deciding whether it is at most 3~\cite{Pee96}. This motivated exact or parametrized algorithms for restricted graph classes.
Polynomial-time algorithms are known for perfect graphs, odd
cycles and their complements~\cite{BBJK11}, and outerplanar
graphs~\cite{BL11}.
Haviv~\cite{Hav25} developed a subgraph-elimination procedure that repeatedly removes structures with exactly determined coding savings, until either the target savings are certified or only \(O(k)\) vertices remain. For deciding whether
$\minrank_{\mathbb F}(G)\leq n-k$, this approach yields an
$|\mathbb F|^{O(k^2)}n^{O(1)}$-time algorithm parameterized by
the rank deficit \(k\) relative to the trivial upper bound \(n=|V(G)|\).
As for approximation algorithms, 
for graphs of binary minrank at most $r$, Chlamtac and
Haviv~\cite{CH11} construct linear index codes in randomized
polynomial time with length $\widetilde O(n^{f(r)})$, where
$f(r)<1$ and $f(3)\approx 0.2574$. 
The best approximation algorithm for general graphs is the clique-cover algorithm of Boppana and
Halld\'orsson~\cite{BH92}, which yields a mere $O(n/\log^2 n)$-approximation
over every field, as observed by Chawin and Haviv~\cite{CH24},
who also give a $2$-approximation for quasi-line graphs.
By contrast, lower bounds currently only rule out arbitrary constant-factor approximation~\cite{CH23}. \\ 

A standard approach to intractable graph problems is to seek
algorithms whose running time is polynomial in $n$ and exponential
in the \emph{treewidth} of $G$, a measure of how closely its structure
resembles a tree. This approach is central to algorithmic graph
theory: given a width-$w$ tree decomposition, problems such as
Maximum Independent Set, Vertex Cover, Maximum Cut, and Dominating
Set admit $2^{O(w)}\poly(n)$-time algorithms \cite{BK08,CFK+15}.
Tree decompositions also accelerate linear algebra: matrix rank and solutions to linear systems can be computed in $O(w^3n)$ arithmetic
operations given a width-$w$ decomposition of the matrix support graph~\cite{FLS+18}, improved to $O(w^2n)$ by F\"urer, Hoppen, and Trevisan~%
\cite{FHT25}%
. Dong, Lee, and Ye~\cite{DLY21} gave a $\widetilde{O}(nw^2\log(1/\varepsilon))$-time algorithm for linear programs, given a width-$w$ decomposition of their dual constraint graph, where $n$ is the number of variables and $\varepsilon$ is the relative accuracy.

For the minrank (i.e., index coding) problem, the closest result to ours in spirit is that of Dau and Chee~\cite{DC15},
who compute minrank in polynomial time for graphs with 
``simple tree structures'' (disjoint 
hereditary pieces, joined by single edges in a tree
with a bounded number of attachment vertices per piece).
Our algorithm handles arbitrary
overlapping vertex-subsets without requiring a separate minrank algorithm
for the constituent subgraphs.

\subsection{Our Results}\label{sec:results}

Our main results are deterministic algorithms parameterized by the \emph{treewidth} of $G$ or its complement.

\paragraph{An exact algorithm parameterized by treewidth.}
The treewidth of a graph measures how far it is from being a tree
and is a widespread measure of parametrized complexity in graph
algorithms~\cite{Bod93}. Informally, the treewidth of $G$ is the smallest possible \emph{width} (the largest bag size minus one) in any \emph{tree decomposition} of $G$, see \cref{sec:preliminaries} for the formal definition. 
Our algorithm uses the ``bags'' of a tree-decomposition of $G$ as \emph{separators}, and performs elimination
calculations across different assignments of the matrix entries.
This  approach replaces the brute-force search over
$q^{2|E(G)|}$ normalized fitting matrices, with a computation whose
exponential dependence is only on the decomposition width.

\begin{thm}[Faster Minrank for Low-Treewidth Graphs]\label{thm:graph}
Given an $n$-vertex graph $G$ and a width-$w$ tree decomposition of $G$ of polynomial size, 
one can compute
$\minrank_{\F_q}(G)$, an optimal fitting matrix, and the number
of normalized fitting matrices of every rank in deterministic time
\[
    q^{(w+1)^2}\poly(n).
\]
\end{thm}

More generally, each entry of an $m\times n$ matrix may be chosen independently from a prescribed nonempty set $S_{ij}\subseteq\F_q$. This includes fixed/free completion, where each entry is either prescribed or unrestricted. The relevant decomposition is of the \emph{bipartite support graph}, whose vertices represent rows and columns and whose edges correspond to entries not forced to zero.

\begin{thm}[Independent entry constraints]\label{thm:completion}
Given independent entry constraints on an $m\times n$ matrix and a width-$w$ tree decomposition of its support graph of polynomial size, one can compute a minimum-rank completion and the number of completions of every rank in deterministic time
\[
 q^{\lfloor(w+1)^2/4\rfloor}\poly(m+n).
\]
\end{thm}

Directed index coding is covered by \cref{thm:completion}: set $S_{ii}=\{1\}$, allow $S_{ij}=\F_q$ at each arc $(i,j)$, and force all remaining entries to zero. The decomposition is of the resulting bipartite support graph. Alternatively, a width-$w$ decomposition of the underlying undirected graph gives support bags of size at most $2(w+1)$ by replacing each vertex with its row and column copies. This gives the bound $q^{(w+1)^2}\poly(n)$ for digraphs as well.

If a tree decomposition is not given, finding one changes only the constant in the quadratic exponent. Indeed, an optimal tree decomposition can be computed in
$2^{O(\operatorname{tw}(G)^2)}\poly(n)$ time by the algorithm of Korhonen and
Lokshtanov~\cite{KL23}, where $\operatorname{tw}(G)$ denotes the treewidth of $G$. Thus omitting the decomposition from the input still gives
$q^{O(w^2)}\poly(n)$ time. The explicit exponent in~\cref{thm:graph}
assumes a supplied decomposition.

The main ingredient of the proof is a representation of partial assignments to the fitting matrix of $G$
by linear relations on the graph \emph{separators}. Even combining these relations by trying every pair gives $q^{2(w+1)^2}\poly(n)$ time, which is already quasipolynomial for polylogarithmic treewidth. To obtain the sharper exponent in \cref{thm:graph}, we reduce this combination to subspace summation and apply an algebraic analogue of the M\"obius transform from our concurrent work~\cite{PW26-arxiv}  %
(see \cref{sec:join}).

\paragraph{A decomposition of the complement.}
The same bound holds when the complement has small treewidth, even if $G$ itself has large treewidth.
\begin{thm}[Minrank from a decomposition of the complement]\label{thm:complement}
Given an $n$-vertex graph $G$ and a width-$w$ tree decomposition of $\overline G$ %
of polynomial size, one can compute $\minrank_{\F_q}(G)$ and an optimal fitting matrix in deterministic time
\[
 q^{(w+1)^2}\poly(n).
\]
\end{thm}
Here we factor a fitting matrix as $M=AB$. The fitting conditions constrain the row and column vectors assigned to each vertex and to adjacent vertices of $\overline G$. The tree decomposition separates these constraints. \Cref{app:complement} gives the proof.

\paragraph{Circuit encodings and SAT reductions.}
We also encode arithmetic circuits sharing $v$ field inputs as fixed/free matrix-completion instances. If each circuit has at most $g$ gates, the construction supplies a path decomposition of width at most $2\lceil\sqrt v\rceil+2g+4$. Satisfying input assignments correspond bijectively to completions of the target rank. Packing Boolean assignments into field inputs then gives a reduction from bounded-clause-width SAT with $N$ variables to completion with support width $w=O(\sqrt N)$, with an explicit leading constant in $w^2$ (\cref{sec:lower}). These are unconditional constructions. We state their ETH- and SETH-based consequences separately, with the assumptions explicit in light of their recent claimed refutation~%
\cite{OAI26ETH}%
. The reductions use general fixed/free entries and do not establish a matching lower bound for graph minrank.

\subsection{Preliminaries and Notation}\label{sec:preliminaries}

Throughout this paper, all vector spaces and matrix ranks are over a fixed finite field $\F_q$.
For a matrix $M\in\F_q^{m\times n}$, we write $\row M$ for its row space and
$\ker M$ for its kernel.
Vectors are columns unless explicitly described as rows. In particular, we write
$M_i=(M_{i1},\ldots,M_{in})^{\mathsf T}$ for row $i$ viewed as a column,
and regard $\row M=\Span\{M_i\}$ as a space of column vectors.
A matrix fitting a graph is \emph{normalized} if all its
diagonal entries equal one.

\paragraph{Tree decompositions.}
A tree decomposition of a graph $G$ is a tree $T$ with bags
$(B_t)_{t\in V(T)}$ such that
$\bigcup_t B_t=V(G)$, every edge of $G$ has both endpoints
in some bag, and the bags containing any fixed vertex induce
a connected subtree of $T$.
Its width is $\max_t|B_t|-1$.
The treewidth $\operatorname{tw}(G)$ is the minimum width
over all tree decompositions of $G$. We call the vertices of $T$ \emph{nodes},
to distinguish them from the vertices of $G$.
A path decomposition is a tree decomposition in which $T$
is a path.

For a rooted decomposition, let $V_t$ be the union of the bags
in the subtree rooted at $t$ and put $I_t=V_t\setminus B_t$.
The decomposition axioms imply that no vertex of $I_t$
occurs outside this subtree, and no edge connects a vertex in $I_t$ to one in
$V(G)\setminus V_t$.
Thus only the bag coordinates can interact with entries
processed later.

\paragraph{Independent entry constraints.}
Given a family $S=(S_{ij})_{i\in[m],j\in[n]}$ of nonempty subsets of $\F_q$,
a \emph{completion} is a matrix $M\in\F_q^{m\times n}$ satisfying
$M_{ij}\in S_{ij}$ for every  %
$i,j$. The \emph{bipartite support graph} of $S$ has
\[
 V=\{r_1,\ldots,r_m\}\mathbin{\dot\cup}\{c_1,\ldots,c_n\},\qquad
 E=\{r_ic_j:S_{ij}\setminus\{0\}\ne\varnothing\}.
\]
Thus an edge represents an entry that is allowed to be nonzero, including a fixed
nonzero entry. The graph is determined by the constraints, before choosing a completion.
The input lists the support edges and their allowed sets. 
All absent entries are forced to zero by default.

The rank enumerator is
\begin{equation}\label{eq:enumerator}
    Z(z)=\sum_{M:\,M_{ij}\in S_{ij}}z^{\rank M}.
\end{equation}
Its coefficient of $z^r$ counts rank-$r$ completions, and its
least nonzero degree is the minimum completion rank.
For graph minrank, $Z_G(z)$ denotes this polynomial with
$S_{ii}=\{1\}$, $S_{ij}=\F_q$ when $ij\in E(G)$, and
$S_{ij}=\{0\}$ otherwise.
The choices of $M_{ij}$ and $M_{ji}$ are independent.
Multiplying $Z_G(z)$ by $(q-1)^n$ counts fitting matrices
with arbitrary nonzero diagonal, since each normalized
matrix has exactly $(q-1)^n$ nonzero row scalings.

\section{Technical overview}\label{sec:overview}

Let $M$ have ones on the diagonal, an independent variable at each directed edge position, and zeros elsewhere. One way to find a minimum-rank fitting matrix is to enumerate $X\in\F_q^{n\times n}$ and solve the linear system $MX=0$ for each $X$. For an optimal fitting matrix $M^*$, the enumeration includes an $X$ with $\col X=\ker M^*$. Any fitting matrix satisfying $MX=0$ then has $\ker M\supseteq\ker M^*$ and hence $\rank M\le\rank M^*$, so it too is optimal. Thus choosing a solution for each consistent system and taking the smallest rank finds the minrank. We will use a tree decomposition to separate these equations into smaller systems that can be solved independently once their shared coordinates and partial sums are fixed.

\subsection{Separating the kernel equations}

Suppose first that $G$ is the disjoint union of $G_1,G_2$. Ordering vertices by component, every fitting matrix and every candidate matrix of kernel vectors have the form
\[
 M=\begin{pmatrix}M_1&0\\0&M_2\end{pmatrix},\qquad
 X=%
\begin{pmatrix}X_1\\X_2\end{pmatrix},\qquad
 MX=0\ \Longleftrightarrow\ M_1X_1=0,\ M_2X_2=0.
\]
The linear systems can be solved independently, and $\rank M=\rank M_1+\rank M_2$. Hence
\begin{equation}\label{eq:disjoint}
 \minrank_{\F_q}(G)=\minrank_{\F_q}(G_1)+\minrank_{\F_q}(G_2),\qquad
 Z_G(z)=Z_{G_1}(z)Z_{G_2}(z).
\end{equation}
A trivial improvement now emerges: for each component $G_i$ with $b_i\le b$ vertices, enumerate $X_i\in\F_q^{b_i\times b_i}$, solve $M_iX_i=0$, and retain a solution of least rank. This takes $O(q^{b^2}\poly(n))$ time over all components.

Now suppose $G=G_1\cup G_2$ and the two subgraphs share a set $B$ of $b$ vertices. Let $I_i=V(G_i)\setminus B$, so $I_1\cap I_2=\varnothing$. Since $G=G_1\cup G_2$, no edge connects the two sets. Split the entries of $M[B,B]$ between two matrices $W_1,W_2$, so $M[B,B]=W_1+W_2$.\footnote{Assign each position in $B\times B$ to one subgraph in advance, and the other contributes zero at that position. Thus each entry, including each diagonal entry, is chosen once.} With rows and columns ordered as $(I_1\mid B\mid I_2)$, write
\begin{equation}\label{eq:shared-blocks}
 M=%
\begin{pmatrix}
 A_1&U_1&0\\
 V_1&W_1+W_2&V_2\\
 0&U_2&A_2
 \end{pmatrix},\qquad
 X=%
\begin{pmatrix}X_1\\X_p\\X_2\end{pmatrix},\qquad
 X_p\in\F_q^{b\times n}.
\end{equation}
The rows of $X_p$ are the shared coordinates of the candidate kernel vectors. The equation $MX=0$ separates into
\begin{align}
 A_1X_1+U_1X_p&=0,\label{eq:shared-first}\\
 A_2X_2+U_2X_p&=0,\label{eq:shared-second}\\
 V_1X_1+W_1X_p+V_2X_2+W_2X_p&=0.\label{eq:shared-boundary}
\end{align}
Once $X_p$ is fixed, the interior equations \eqref{eq:shared-first} and \eqref{eq:shared-second} involve separate choices of matrix entries and kernel coordinates. To satisfy \eqref{eq:shared-boundary} as well, the two subgraphs must produce opposite partial sums. Write these sums as
\[
 Q_i=V_iX_i+W_iX_p\in\F_q^{b\times n}.
\]
For fixed $X_p,Q_1,Q_2$ with $Q_1+Q_2=0$, the two systems
\[
 A_iX_i+U_iX_p=0,\qquad V_iX_i+W_iX_p=Q_i\qquad(i=1,2)
\]
can be solved independently. Any two solutions then satisfy all three equations \eqref{eq:shared-first}--\eqref{eq:shared-boundary}. But even enumerating $X_p,Q_1$ takes $q^{2bn}$ choices, before searching the interior coordinates $X_i$. We need to describe the possible shared coordinates and partial sums without listing them.

\paragraph{Combining the two subgraphs.}
For fixed matrix entries, every column of $X$ satisfies the same linear equations, so it suffices to describe one column. Write $x$ for a column of $X_p$, $x_i$ for the corresponding column of $X_i$, and $y$ for that of $Q_i$. The possible pairs $(x,y)$ form the subspace
\[
 R_i=\{(x,y)\in\F_q^b\oplus\F_q^b:\exists x_i\in\F_q^{|I_i|},\ A_i x_i+U_i x=0,\ y=V_i x_i+W_i x\}.
\]

\begin{defn}[Linear relation]\label{def:linear-relation}
A \emph{linear relation} between $\F_q^a$ and $\F_q^c$ is a subspace
\[
 R\le\F_q^a\oplus\F_q^c.
\]
Its elements are pairs $(x,y)$, and a given $x$ may be paired with several values of $y$ or with none.
\end{defn}

A basis of $R_i$ can be computed by Gaussian elimination on the displayed equations, followed by projection onto $(x,y)$. One linear relation therefore describes the shared coordinates and partial sums for every possible kernel vector.

The two subgraphs use the same vector $x$, and their partial sums add. Their combined linear relation is
\begin{equation}\label{eq:join}
 R_1\join R_2
 =\{(x,y_1+y_2):(x,y_1)\in R_1,\ (x,y_2)\in R_2\}.
\end{equation}
For $R=R_1\join R_2$, the shared coordinates that extend to a full kernel vector are exactly those paired with zero. Write
\[
 K(R)=\{x:(x,0)\in R\},\qquad R(0)=\{y:(0,y)\in R\}.
\]
\Cref{lem:boundary} shows that
\begin{equation}\label{eq:two-part-rank}
 \rank M=\rank A_1+\rank A_2+b+\dim R(0)-\dim K(R).
\end{equation}
Thus each subgraph need only retain its linear relation $R_i$ and interior rank $\rank A_i$. Let $F_i(R_i,z)$ count its assignments with linear relation $R_i$, weighting each by $z^{\rank A_i}$. The product formula for disconnected components becomes
\begin{equation}\label{eq:shared-enumerator}
 Z_G(z)=\sum_R z^{b+\dim R(0)-\dim K(R)}
 \sum_{R_1\join R_2=R}F_1(R_1,z)F_2(R_2,z).
\end{equation}
Every fitting matrix has a unique restriction to the entries assigned to each subgraph, so it is counted once. When $B=\varnothing$, the outer factor is one and we recover \eqref{eq:disjoint}.

\begin{figure}[H]
  \centering
  \setlength{\abovecaptionskip}{5pt}
  \def\localEliminationTopScale{0.62}
  \subfloat[\label{fig:local-elimination-graph}]{%
    \makebox[0.48\linewidth][c]{%
      \includegraphics[scale=\localEliminationTopScale]{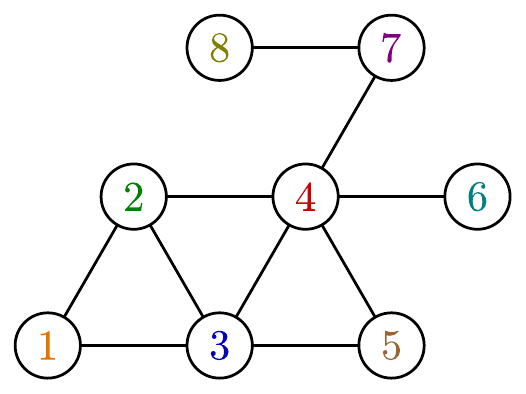}}}%
  \hfill
  \subfloat[\label{fig:local-elimination-decomposition}]{%
    \makebox[0.48\linewidth][c]{%
      \includegraphics[scale=\localEliminationTopScale]{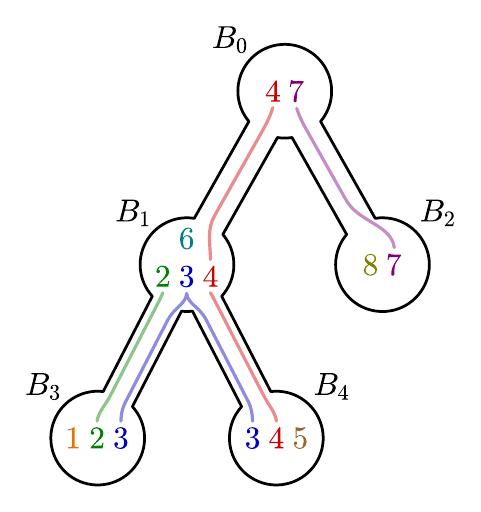}}}

  \vspace{0.3em}
  \subfloat[\label{fig:local-elimination-matrix}]{%
    \makebox[0.48\linewidth][c]{%
      \includegraphics[width=0.46\linewidth,height=6.2cm,keepaspectratio]{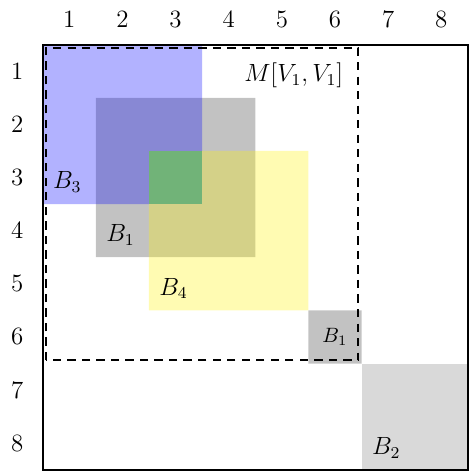}}}%
  \hfill
  \subfloat[\label{fig:local-elimination-partition}]{%
    \makebox[0.48\linewidth][c]{%
      \includegraphics[width=0.46\linewidth,height=6.2cm,keepaspectratio]{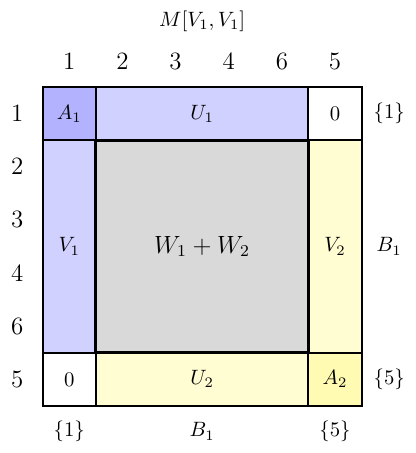}}}

  \caption{Separating the kernel equations.
  (a) A graph $G$ and (b) a width-$3$ tree decomposition rooted at $B_0$.
  At node $1$, the bag is $B_1=\{2,3,4,6\}$ and $V_1=\{1,\ldots,6\}$.
  (c) The submatrix $M[V_1,V_1]$ inside a fitting matrix $M$.
  (d) The same submatrix ordered as $(\{1\}\mid B_1\mid\{5\})$,
  with blocks named as in \eqref{eq:shared-blocks}.
  The two zero blocks follow from the absence of an edge between vertices $1$ and $5$.
  Splitting $M[B_1,B_1]=W_1+W_2$ gives two subgraphs whose equations interact only on $B_1$.}
  \label{fig:local-elimination}
\end{figure}

\subsection{Recursion on a tree decomposition}\label{subsec:general-recursion}
The same calculation applies recursively along a tree decomposition. Assume the decomposition is rooted and binary.\footnote{Replace a bag with $k>2$ children by a chain of $k-1$ copies. Each nonfinal copy has one original child and the next copy as children, and the final copy has two original children. Bag sizes and connectedness are preserved. Different bags may contain the same vertex set.}
For a node $t$ with bag $B_t$, let $V_t$ be the union of the bags in its subtree and $I_t=V_t\setminus B_t$. By the definition of a tree decomposition, no edge connects a vertex in $I_t$ to a vertex in $V(G)\setminus V_t$. If $t$ has two children, the vertices in their subtrees outside $B_t$ form disjoint sets with no edges between them, again by the decomposition axioms. Adding $B_t$ to both subgraphs gives the separation in \eqref{eq:shared-blocks}, as \cref{fig:local-elimination} illustrates.

At each node we retain the same two objects: a linear relation on the bag and the rank of the interior block. \Cref{subsec:nice} gives their updates when a vertex or entry is processed. The remaining difficulty is to combine the counts for all possible $R_1\join R_2$ without trying every pair $R_1,R_2$.

\subsection{Combining counts by subspace transforms}\label{subsec:overview-dp}
A bag of size $b$ has
\[
 \Nq(2b)=\Theta_q(q^{b^2})
\]
possible linear relations, where $\Nq(d)$ is the number of

subspaces of $\F_q^d$. At node $t$, use the polynomial $F_t(R,z)$ to count the assignments below it with linear relation $R$, weighted by their interior rank as above. When $t$ has children $u,v$ with the same bag, their interior ranks add, giving
\begin{equation}\label{eq:convolution}
 F_t(R,z)=\sum_{R_1\join R_2=R}F_u(R_1,z)F_v(R_2,z).
\end{equation}
A direct computation tries $\Nq(2b)^2=\Theta_q(q^{2b^2})$ pairs. This already gives a $q^{2(w+1)^2}\poly(n)$-time algorithm, so the representation by linear relations suffices for quasipolynomial time at polylogarithmic treewidth. To obtain the exponent in \cref{thm:graph}, we evaluate all the sums in \eqref{eq:convolution} in $\Nq(2b)\poly(b)$ arithmetic operations.

Equation~\eqref{eq:convolution} is a convolution on linear relations: it sums products over pairs with a prescribed join. As with ordinary convolution, a change of coordinates lets us compute these sums faster. We use the following subspace transform from our companion paper.

\begin{thm}[Fast subspace summation, {\cite[Theorem~1]{PW26-arxiv}}]\label{thm:subspace-transform}
Let $p$ be the characteristic of $\F_q$. For weights $f(S)$ in a commutative ring in which $p$ is invertible, the subspace zeta transform
\[
 (\mathsf Z f)(R)=\sum_{S\le R}f(S),\qquad R\le\F_q^d,
\]
and its inverse can each be computed in $O_q(d^2\Nq(d))$ arithmetic operations. The same bound holds for the transpose, which sums over superspaces, and its inverse.
\end{thm}

\Cref{sec:join} expresses the join convolution using these subspace sums and ordinary additive convolution. Together they evaluate \eqref{eq:convolution} in $\Nq(2b)\poly(b)$ %

arithmetic operations. Since each bag has $b\le w+1$ vertices, separating the equations along the decomposition and combining their counts takes $q^{(w+1)^2}\poly(n)$ time. At the root, all equations have been combined and the resulting polynomial is $Z_G(z)$, whose least nonzero degree is the minrank.

\paragraph{Relation to earlier work.}
Eliminating interior variables on a tree decomposition builds on sparse linear algebra~\cite{FLS+18,FHT25}. Bl\"aser and Hoffmann~\cite{BH11} also retainthe effect of eliminated vertices on a small boundary, evaluating the multivariate interlace polynomial in $2^{3w^2+O(w)}n$ arithmetic operations. Their polynomial sums over induced subgraphs of a fixed graph, with possible loop toggles, and uses ranks of symmetric adjacency matrices over $\F_2$. Here the matrix dimensions stay fixed while entries vary independently, even at the two positions of an undirected edge, and matrices may be rectangular over any fixed finite field. Thus their result does not directly compute our completion rank enumerator.

Rank minimization in matrices with prescribed entries and variables is classical. Buss, Frandsen, and Shallit~%
\cite{BFS99} %
prove NP-hardness in a model allowing repeated variables. Harvey, Karger, and Yekhanin~%
\cite{HKY06} %
study maximum-rank completion. Our entries are independent, and our parameter is the treewidth of the entire support graph. Earlier minrank algorithms treat particular tree-like graph compositions~\cite{DC15}, while other completion algorithms parameterize covers of unspecified entries~\cite{GKO+18}.

Using zeta and M\"obius transforms to accelerate convolution is an established technique~\cite{BHKK07,Mal10,Mal15}. Our contribution here is the reduction of \eqref{eq:convolution} to subspace transforms and additive convolution with only $\poly(b)$ arithmetic operations per linear relation. We then invoke~%
\cite{PW26-arxiv}%
, whose transform construction is independent of minrank. For the complement, standard constraint-satisfaction dynamic programming~%
\cite{Fre90} %
gives the $q^{2(w+1)^2}\poly(n)$ baseline. Grouping bag assignments into orbits under changes of basis gives the sharper bound in \cref{thm:complement}. In \cref{sec:lower}, we use arithmetic encodings by fixed/free rank constraints~\cite{Shi16}, arranging them within pathwidth $2\sqrt v+O(1)$ for $v$ field inputs and bounded-size tests. \Cref{sec:sampling} studies a separate algorithm that samples kernel equations to recover a low-rank fitting matrix.

\section{The exact dynamic program}\label{sec:dp}
We prove \cref{thm:completion}, from which \cref{thm:graph} %
follows by replacing each graph vertex with its row and column copies. Given the entry constraints $S=(S_{ij})_{i\in[m],j\in[n]}$, our task is to compute
\[
 \min\{\rank M:M\in\F_q^{m\times n},\ M_{ij}\in S_{ij}\text{ for all }i,j\},
\]
together with a minimizing matrix and the rank enumerator $Z(z)$. Let $w$ be the width of the supplied decomposition of the bipartite support graph of $S$.

To justify grouping assignments by their relations, we first prove that the linear relation and the recorded rank determine the rank of every completed matrix. We work with the bipartite support graph, whose row and column vertices are distinct. For sets $J_1,J_2$ of support vertices, use the convention
\[
 M[J_1,J_2]=M[\{i:r_i\in J_1\},\{j:c_j\in J_2\}].
\]
Such a submatrix can be rectangular. For a bag with $a$ column vertices and $c$ row vertices, write $(x,y)\in\F_q^a\oplus\F_q^c$ for a pair in its linear relation: $x$ gives the bag's kernel coordinates and $y$ gives its row partial sums.

\subsection{Why the linear relation and interior rank suffice}
For a linear relation $R\le\F_q^a\oplus\F_q^c$, write
\[
 \dom R=\{x:\exists y,\ (x,y)\in R\},\qquad
 R(0)=\{y:(0,y)\in R\}.
\]
The first is the set of possible $x$, and the second consists of the $y$ paired with $x=0$. If $(x,y)\in R$, all vectors paired with that $x$ form $y+R(0)$.

\Needspace{16\baselineskip}
\begin{lem}[Rank of a completed matrix]\label{lem:boundary}
Order the rows and columns as $(I_1\mid B\mid I_2)$, as in \eqref{eq:shared-blocks}, and write
\begin{equation}\label{eq:continuation}
 M=%
\begin{pmatrix}
 A_1&U_1&0\\
 V_1&W_1+W_2&V_2\\
 0&U_2&A_2
 \end{pmatrix}.
\end{equation}
The blocks $A_i$ may be rectangular, and the boundary has $a$ columns and $c$ rows. For $i=1,2$, let
\[
 R_i=\{(x,y)\in\F_q^a\oplus\F_q^c:\exists x_i,\ A_i x_i+U_i x=0,\ y=V_i x_i+W_i x\},
\]
where $x_i$ has one coordinate per column of $A_i$. Put $R=R_1\join R_2$ and $K(R)=\{x:(x,0)\in R\}$. Then
\begin{equation}\label{eq:rank}
 \rank M=\rank A_1+\rank A_2+a+\dim R(0)-\dim K(R).
\end{equation}
\end{lem}
\begin{proof}
Write a kernel vector as $(x_1,x,x_2)$. Projection onto $x$ maps $\ker M$ onto $K(R)$. Its kernel consists of $x_i\in\ker A_i$ such that $V_1x_1+V_2x_2=0$. The map $(x_1,x_2)\mapsto V_1x_1+V_2x_2$ has image $R(0)$, so
\[
 \dim\ker M=\dim\ker A_1+\dim\ker A_2-\dim R(0)+\dim K(R).
\]
The matrix $M$ has $a$ more columns than $A_1$ and $A_2$ together, giving \eqref{eq:rank} by rank--nullity.
\end{proof}

For a fixed second subgraph, $\rank M-\rank A_1$ depends only on $R_1$. Thus assignments with the same linear relation have the same effect on every continuation, apart from their already recorded interior ranks. Taking $a=c=b$ gives \eqref{eq:two-part-rank} in the overview.

\subsection{The recursion for one assignment}\label{subsec:nice}
We now calculate how the linear relation and the interior rank change under each local operation.

\paragraph{Processing one entry or coordinate at a time.}
First reduce the supplied decomposition by contracting child bags contained in their parent bags. Each remaining nonroot bag introduces a vertex absent from its parent, and connectedness prevents the same vertex from being introduced twice. Thus at most one more bag than support vertices remains, without increasing width. This preprocessing takes time polynomial in the original decomposition's encoding length. The stated running times apply after it.

To handle one entry or coordinate at a time, refine this decomposition into \emph{nice form}, with empty leaves and root~\cite[Chapter~7]{CFK+15}. Each nonleaf bag introduces or forgets one row or column, introduces one entry while both indices are present, or joins two children with the same vertex set. Introduce every support entry exactly once, including fixed nonzero entries. The refinement inserts subsets or copies of existing bags, preserving width and using polynomially many bags.

As in the overview, the boundary is the whole bag $B_t$, and $I_t=V_t\setminus B_t$ consists of the forgotten rows and columns. Let $\Omega_{\le t}$ be the entry positions introduced in the subtree. A choice of their values defines a partial matrix $M_t\in\F_q^{m\times n}$, with $(M_t)_{ij}\in S_{ij}$ at these positions and zeros elsewhere. For this fixed choice, order the rows and columns by $(I_t\mid B_t)$ and write
\[
 M_t[V_t,V_t]=
\begin{pmatrix}A&U\\V&W\end{pmatrix}.
\]
If the bag has $a$ column vertices and $c$ row vertices, its linear relation is
\begin{equation}\label{eq:relation}
 R(M_t)=\left\{(x,y)\in\F_q^a\oplus\F_q^c:\exists u,\
 M_t[V_t,V_t]\begin{pmatrix}u\\x\end{pmatrix}
 =\begin{pmatrix}0\\y\end{pmatrix}\right\},
\end{equation}
where $u$ has one coordinate per interior column. This is the linear relation of \cref{lem:boundary} for a single subgraph.

For each operation, the table below gives the new linear relation $R'$ from the child relation $R$. At an entry introduction, $\alpha\in S_{ij}$ is the chosen value. Here $e_i$ is the unit vector in row coordinate $i$, and a subscript $-i$ deletes coordinate $i$ from the relevant vector. Append new coordinates and restore the bag's label order after each operation.
\[
\begin{array}{l|l}
 \text{operation}&R'\\ \hline
 \text{introduce row}&\{(x,(y,0)):(x,y)\in R\}\\[3pt]
 \text{introduce column}&\{((x,v),y):(x,y)\in R,\ v\in\F_q\}\\[3pt]
 \text{assign entry }(i,j)&\{(x,y+\alpha x_je_i):(x,y)\in R\}\\[3pt]
 \text{forget row }i&\{(x,y_{-i}):(x,y)\in R,\ y_i=0\}\\[3pt]
 \text{forget column }j&\{(x_{-j},y):(x,y)\in R\}
\end{array}\]
A new column adds an unrestricted vector coordinate, and a new row initially contributes zero to the product. Assigning entry $(i,j)$ adds $\alpha x_j$ to $y_i$. A forgotten row must have $y_i=0$ because no later column affects it. A forgotten column becomes an interior variable, so its coordinate may take any value consistent with the equations.

It remains to compute the increase $\delta$ in interior rank. The first three operations leave the interior block unchanged, so $\delta=0$. For the two forgetting operations, write $V[i,:]$ for row $i$ of $V$ and $U[:,j]$ for column $j$ of $U$ in %
the current partial matrix. Then
\[
\begin{array}{c|c|c}
 \text{operation}&\text{new interior block}&\delta\\ \hline
 \text{forget row }i&\begin{pmatrix}A\\V[i,:]\end{pmatrix}
   &\dim R(0)-\dim R'(0)\\[5pt]
 \text{forget column }j&(A\;U[:,j])
   &1+\dim\dom R'-\dim\dom R
\end{array}\]
Appending $V[i,:]$ raises the rank exactly when it is nonzero on $\ker A$, equivalently when coordinate $i$ is nonzero somewhere on $R(0)$. Appending $U[:,j]$ leaves the rank fixed exactly when $U[:,j]\in\col A$, or the unit vector of column coordinate $j$ belongs to $\dom R$. Precisely in this case, deleting coordinate $j$ decreases the domain dimension. Thus both displayed increments belong to $\{0,1\}$.

At a join, every entry in $\Omega_{\le t}$ is introduced in exactly one child subtree, so $M_t=M_u+M_v$. Conversely, $M_t$ uniquely determines each child matrix by restriction to its introduced positions. The children's forgotten vertices are disjoint, and no support edge connects the two sets. Use subscripts $u,v$ for the blocks of the child matrices on $(I_u\mid B_t)$ and $(I_v\mid B_t)$. The combined matrix, with the two interiors followed by the bag, is
\[
\begin{pmatrix}
 A_u&0&U_u\\
 0&A_v&U_v\\
 V_u&V_v&W_u+W_v
 \end{pmatrix}.
\]
The interior ranks add. The children use the same $x$, and their vectors $y$ add, so the new linear relation is $R(M_u)\join R(M_v)$ from \eqref{eq:join}. This completes the recursion for fixed entries.

\subsection{Collect assignments with the same linear relation%
}
Process the nodes from leaves to root. The table at $t$ is
\begin{equation}\label{eq:table}
 F_t(R,z)=\sum_{M_t:\,R(M_t)=R}z^{\rank M_t[I_t,I_t]},
\end{equation}
where the sum ranges over the entries assigned in the subtree, with each $(M_t)_{ij}\in S_{ij}$. Thus $F_t(R,z)$ counts partial matrix assignments by their interior rank. The vectors $u$ in \eqref{eq:relation} describe these assignments' linear relations and are not counted again.
Initialize every parent table to zero. At an empty leaf set $F_t(\{0\},z)=1$. At a one-child bag $t$ with child $u$, apply the corresponding relation update and rank increment above, adding
\[
 z^\delta F_u(R,z)\quad\text{to}\quad F_t(R',z)
\]
for every child state $R$. At an entry introduction, perform this update for every allowed value $\alpha\in S_{ij}$ and add all contributions. At a join, use the convolution in \eqref{eq:convolution}, evaluated by \cref{alg:join} in \cref{sec:join}.

Each entry is assigned once, and child assignments at a join are independent. The fixed-assignment recursion therefore proves \eqref{eq:table} by induction. At the empty root, every coordinate is interior and the only relation is $\{0\}$, so the answer is $F_{\mathrm{root}}(\{0\},z)=Z(z)$. Every non-join step takes polynomial time per linear relation by Gaussian elimination.

\paragraph{Number of states.}
Let $\qbinom bj$ count the $j$-dimensional subspaces of $\F_q^b$. Counting their ordered bases gives
\begin{equation}\label{eq:subspaces}
 \qbinom bj
 =\prod_{i=0}^{j-1}\frac{q^b-q^i}{q^j-q^i}
 =\Theta_q(q^{j(b-j)}),\qquad
 \Nq(b):=\sum_{j=0}^b\qbinom bj
 =\Theta_q(q^{\lfloor b^2/4\rfloor}).
\end{equation}
The constants are uniform: the products of $1-q^{-i}$ are bounded away from zero, and $j(b-j)=b^2/4-(j-b/2)^2$, so terms decrease quadratically away from the middle dimension. A support bag of size $b$ therefore needs at most $\Nq(b)$ table entries. It remains to combine two tables in $\Nq(b)\poly(b)$ arithmetic operations.

\section{Fast joins}\label{sec:join}
The remaining cost is the sum over pairs in \eqref{eq:convolution}. Let $f,g$ be the two child tables, whose values are polynomials in $z$. We express the operation $R_1\join R_2$ using addition and intersection, then use subspace sums to reduce it to ordinary additive convolution.

\subsection{Linear measurements}
For a fixed $x$, the vectors $y$ paired with it differ by elements of $R(0)$. A linear functional takes the same value on all of them exactly when it vanishes on $R(0)$. We therefore represent $R\le\F_q^a\oplus\F_q^c$ by
\begin{equation}\label{eq:triple}
 \begin{aligned}
 D&=\dom R,&
 L&=\{\lambda\in\F_q^{1\times c}:\lambda y=0\text{ for every }y\in R(0)\},\\
 \beta(x,\lambda)&=\lambda y&&\bigl((x,y)\in R,\ \lambda\in L\bigr).
 \end{aligned}
\end{equation}
The value $\beta(x,\lambda)$ is independent of the chosen $y$, so $\beta$ is a bilinear form on $D\times L$. Conversely,
\begin{equation}\label{eq:recover}
 R=\{(x,y):x\in D,\ \lambda y=\beta(x,\lambda)\text{ for all }\lambda\in L\}.
\end{equation}

On a basis of $L$, these equations have independent rows, so they are consistent for every $x\in D$. Their homogeneous solutions are exactly $R(0)$, so they recover precisely the vectors paired with $x$. At a join, the domains $D_1,D_2$ intersect and the spaces $R_1(0),R_2(0)$ add. A functional $\lambda$ vanishes on $R_1(0)+R_2(0)$ exactly when it belongs to $L_1\cap L_2$. For such a functional, $\lambda(y_1+y_2)=\beta_1(x,\lambda)+\beta_2(x,\lambda)$, so
\begin{equation}\label{eq:overview-triple}
 (D_1,L_1,\beta_1)\join(D_2,L_2,\beta_2)
 =(D_1\cap D_2,L_1\cap L_2,\beta_1+\beta_2),
\end{equation}
where both forms are restricted to the common spaces. We will write $f(D,L,\beta)$ for $f(R)$ when $R$ is represented by these three objects, and similarly for the other tables.

\subsection{Separating restriction from addition}
The join in \eqref{eq:overview-triple} restricts both forms to common spaces before adding them. We first sum all contributions that give the same restricted form. Define
\begin{equation}\label{eq:restriction-transform}
 (\mathcal T f)(D,L,\beta)
 =\sum_{\substack{E\supseteq D,\ F\supseteq L}}
   \ \sum_{\gamma:\,\gamma|_{D\times L}=\beta} f(E,F,\gamma),
\end{equation}
where $\gamma$ ranges over bilinear forms on $E\times F$. Thus the weight of $(E,F,\gamma)$ contributes to the entry $(D,L,\gamma|_{D\times L})$ for each $D\le E$ and $L\le F$.

\begin{lem}[Transforming a join]\label{lem:join}
The transform $\mathcal T$ is invertible. If $h(R)=\sum_{R_1\join R_2=R}f(R_1)g(R_2)$, then
\begin{equation}\label{eq:fourier-join}
 (\mathcal T h)(D,L,\beta)
 =\sum_{\beta_1+\beta_2=\beta}
   (\mathcal T f)(D,L,\beta_1)(\mathcal T g)(D,L,\beta_2).
\end{equation}
\end{lem}
\begin{proof}
For child relations $(D_i,L_i,\gamma_i)$, their join contributes to the left-hand side exactly when both $D_i$ contain $D$, both $L_i$ contain $L$, and
\[
 \gamma_1|_{D\times L}+\gamma_2|_{D\times L}=\beta.
\]Grouping the pairs by their two restricted forms gives \eqref{eq:fourier-join}. To invert $\mathcal T$, process pairs $(D,L)$ in decreasing order of $\dim D+\dim L$: the sum in \eqref{eq:restriction-transform} contains $f(D,L,\beta)$ itself, and every other term comes from a larger pair already recovered. Below we implement this inversion without listing those terms.
\end{proof}

For fixed $D,L$, choose bases of these spaces. A form $\beta$ is then a $\dim D\times\dim L$ matrix, and \eqref{eq:fourier-join} is ordinary additive convolution on its entries. The standard fast convolution algorithm evaluates it in $O_q((h+1)q^h)$ coefficient operations, where $h=\dim D\dim L$%
. \Cref{app:additive-convolution} recalls this routine. The remaining task is to compute $\mathcal T$ and its inverse using subspace sums.

\subsection{Computing the restriction sums}
The lower subspace zeta transform sums over all contained subspaces:
\[
 (\mathsf Z f)(R)=\sum_{S\le R}f(S).
\]%
We use this transform, its transpose (which sums over superspaces), and their inverses as black boxes from \cref{thm:subspace-transform}. To express $\mathcal T$ through them, separate a containment $S\le R$ according to the domain of $S$.

For $E\le\dom R$, let
\[
 R|_E=\{(x,y)\in R:x\in E\}.
\]
This restriction keeps all vectors paired with each $x\in E$, so $(R|_E)(0)=R(0)$. Consider the two sums
\begin{equation}\label{eq:split-containment}
 (\mathsf C f)(R)=\sum_{E\le\dom R}f(R|_E),\qquad
 (\mathsf B f)(R)=\sum_{\substack{S\le R\\\dom S=\dom R}}f(S).
\end{equation}
The first restricts the domain while keeping $R(0)$ fixed, and the second sums over subrelations with the same domain. Every $S\le R$ has a unique domain $E$, and satisfies $S\le R|_E$. Consequently,
\begin{equation}\label{eq:zeta-factorization}
 \mathsf Z=\mathsf C\mathsf B.
\end{equation}

Here a transpose refers to the matrix of the corresponding linear transform on tables. Transposing $\mathsf C$ reverses the restriction: $(\mathsf C^{\mathsf T}f)(S)$ sums $f(Q)$ over relations $Q$ whose restriction to $\dom S$ equals $S$. Applying $\mathsf B$ next therefore gives
\[
 (\mathsf B\mathsf C^{\mathsf T}f)(R)
 =\sum_{\substack{Q:\,\dom Q\supseteq D\\Q|_D\le R}}f(Q),
 \qquad D=\dom R.
\]
If $R=(D,L,\beta)$ and $Q=(E,F,\gamma)$, the two conditions in this sum say precisely that $E\supseteq D$, $F\supseteq L$, and $\gamma|_{D\times L}=\beta$. Hence
\begin{equation}\label{eq:transform-factorization}
 \mathcal T=\mathsf B\mathsf C^{\mathsf T}
 =\mathsf C^{-1}\mathsf Z\mathsf C^{\mathsf T}
 =\mathsf B(\mathsf B^{\mathsf T})^{-1}\mathsf Z^{\mathsf T}.
\end{equation}
Both $\mathsf B$ and $\mathsf C$ sum over contained subspaces and include the input itself, so their matrices are triangular with diagonal one and are invertible.

Each factorization uses the full subspace transform and two restricted transforms. To compute the latter with the same black box, consider their tables separately.

\paragraph{Fixed space $R(0)$.}
For $\mathsf C$, fix $K=R(0)\le\F_q^c$ and pass to the quotient
$\F_q^a\oplus(\F_q^c/K)$. Each relation becomes the graph of a linear map from its domain to $\F_q^c/K$: the pair $(x,y)$ becomes $(x,y+K)$, and this coset is unique for each $x$. A subspace is such a graph exactly when it meets $\{0\}\oplus(\F_q^c/K)$ only at zero. Containment of two graphs means that one map restricts to the other, so $\mathsf C$ is the ordinary lower zeta transform on these graphs.

We can apply the full transform in dimension $a+c-\dim K$ by setting the entries for all other subspaces to zero and keeping only graph outputs. The same procedure works for its transpose and both inverses: every subspace of a graph is again a graph, so no intermediate subspace in an inclusion between graphs leaves this family.

\paragraph{Fixed domain.}
For $\mathsf B$, fix $D\le\F_q^a$ and work in $D\oplus\F_q^c$. Its linear relations are exactly the subspaces that project onto all of $D$. Thus $\mathsf B$ is the lower zeta transform on this family. Set the other entries to zero, apply the full transform in dimension $\dim D+c$, and keep the outputs with domain $D$. This also works for the transpose and inverses, since every superspace of a relation with domain $D$ still projects onto $D$.

Use the factorization through $\mathsf C$ when $a\ge c$, and the one through $\mathsf B$ when $a<c$. The cost bound below shows that these subspace tables have total size $O_q(\Nq(a+c))$. Inverting the three operations in reverse order computes $\mathcal T^{-1}$.

\begin{algorithm}[H]

\caption{$\RelationJoin(f,g)$}\label{alg:join}
\KwIn{Tables on linear relations in $\F_q^a\oplus\F_q^c$, represented by \eqref{eq:triple}.}
\KwOut{$h(R)=\sum_{R_1\join R_2=R}f(R_1)g(R_2)$.}
$u\gets\mathcal T f$, $v\gets\mathcal T g$, using \eqref{eq:transform-factorization}\;
\ForEach{$D\le\F_q^a$, $L\le\F_q^{1\times c}$}{
 Compute $\widetilde{h}(D,L,\cdot)$ by additive convolution of $u(D,L,\cdot)$ and $v(D,L,\cdot)$\;
}
\Return{$\mathcal T^{-1}\widetilde{h}$}

\end{algorithm}

\begin{prop}[Cost of a join]\label{prop:join-cost}
For $b=a+c$, a join takes $O_q((b+1)^2\Nq(b))$ coefficient operations and $\Nq(b)\poly(b)$ indexing time. Integer polynomial tables add only a polynomial factor in the degree and coefficient bit length.
\end{prop}
\begin{proof}
For each $D,L$, there are $q^{\dim D\dim L}$ bilinear forms. Since \eqref{eq:triple} represents every linear relation uniquely,
\begin{equation}\label{eq:conservation}
 \sum%
_{D,L}q^{\dim D\dim L}=\Nq(a+c).
\end{equation}
The transformed table uses these same indices. For example, when $a=c=1$, the pair $D=L=\F_q$ admits $q$ forms, and each of the other three pairs admits only the zero form, giving $q+3=\Nq(2)$ entries. Summing the additive-convolution costs over $D,L$ gives $O_q((b+1)^2\Nq(b))$ operations.

It remains to bound the subspace-transform work. If $a\ge c$, the tables for $\mathsf C$ have total size
$\sum_{K\le\F_q^c}\Nq(b-\dim K)$. If $a<c$, those for $\mathsf B$ have total size
$\sum_{D\le\F_q^a}\Nq(c+\dim D)$. Writing $s=\min\{a,c\}$, either sum equals
\begin{equation}\label{eq:auxiliary-tables}
 \sum_{j=0}^{s}\qbinom{s}{j}\Nq(b-j)=O_q(\Nq(b)).
\end{equation}
Indeed, \eqref{eq:subspaces} bounds its $j$th term by a constant depending only on $q$ times
\[
 q^{j(s-j)+(b-j)^2/4}
 =q^{b^2/4-|a-c|j/2-3j^2/4},
\]
and the factors $q^{-3j^2/4}$ have a bounded sum. Write $p$ for the characteristic of $\F_q$. Each full subspace transform or inverse in dimension $d\le b$ costs $O_q((d+1)^2\Nq(d))$ operations over a commutative coefficient ring in which $p$ is invertible~%
\cite[Theorem~1]{PW26-arxiv}%
. Thus \eqref{eq:transform-factorization} and \eqref{eq:auxiliary-tables} give the same bound for

$\mathcal T$ and its inverse. Gaussian elimination converts each subspace index in $\poly(b)$ time%
. \Cref{app:arithmetic} gives the indexing and exact-arithmetic details.
\end{proof}

\paragraph{Finish the upper bounds.}
A support bag has $b\le w+1$. \Cref{prop:join-cost}, \eqref{eq:subspaces}, and the non-join updates prove the counting bound in \cref{thm:completion}. For graph minrank, replace every vertex in every graph bag by its row and column copies. Each copy occurs in the same connected set of bags as the original vertex. The new bags cover both directed entries of each edge and every diagonal entry, and have support width at most $2w+1$. Applying \cref{thm:completion} gives $q^{(w+1)^2}\poly(n)$, proving \cref{thm:graph}.

For a minimum-rank witness, let $r$ be the least nonzero degree of the root polynomial. Fix one entry at a time to a value preserving a positive coefficient of $z^r$, recomputing the enumerator for each candidate. Some value always works, since the alternatives partition the rank-$r$ completions. There are at most $q$ trials per support entry. Fixing entries adds no support edges, so the same decomposition remains valid, and the extra factor is polynomial.

\label{page:main-end}
\clearpage
\appendix

\section{Exact arithmetic and boundary states}\label{app:arithmetic}
The companion paper~%
\cite[Appendix~D]{PW26-arxiv} %
supplies the subspace-transform indices. We explain their use for relation tables and give an exact modular implementation, then prove the converse to \cref{lem:boundary}. For a bag with $a$ column coordinates and $c$ row coordinates, put $b=a+c$.

\subsection{Canonical coordinates and indexing}
Order bag coordinates by their labels and represent every subspace by its reduced row-echelon basis. Enumerate these bases by choosing the pivot columns and the allowed free entries, in $\poly(b)$ time per subspace. To obtain $(D,L,\beta)$ from $R$, project $R$ onto its $x$-coordinates and compute $R(0)$ and the row vectors $L$ vanishing on it. For each basis vector $d_i$ of $\dom R$, solve $(d_i,y_i)\in R$ for $y_i$. Then $\beta(d_i,\lambda_j)=\lambda_j y_i$ is independent of that choice. Conversely, solve \eqref{eq:recover} to recover $R$.

For a $\mathsf C$ table with fixed $K=R(0)$, extend a basis of $K$ to one of $\F_q^c$, so the added vectors give coordinates on $\F_q^c/K$. Enumerate subspaces of $\F_q^a\oplus(\F_q^c/K)$, and test by Gaussian elimination whether each meets the second summand only at zero. For those that do, its inverse image under the quotient map is the corresponding relation $R$. For a $\mathsf B$ table with fixed domain $D$, choose a basis of $D$, enumerate subspaces of $D\oplus\F_q^c$, and keep those whose projection onto $D$ has full rank. These tests also identify the entries to set to zero before each subspace transform. With the choice between $\mathsf B$ and $\mathsf C$ in \cref{sec:join}, \eqref{eq:auxiliary-tables} bounds the total number of enumerated subspaces by $O_q(\Nq(b))$. Each conversion takes $\poly(b)$ time.

\subsection{Ordinary additive convolution}\label{app:additive-convolution}
For completeness, the convolution routine used in \eqref{eq:fourier-join} takes two functions $u,v$ on $\F_q^h$ and computes
\[
 (u*v)(x)=\sum_{x_1+x_2=x}u(x_1)v(x_2).
\]Here $h=\dim D\dim L$, and a vector in $\F_q^h$ lists the entries of a bilinear form in fixed bases. We recall the formulas over the complex numbers, then give an exact coefficient ring below. Write $q=p^e$, choose a nonzero $\F_p$-linear map $\theta:\F_q\to\F_p$, and put $\psi(t)=\zeta^{\theta(t)}$, where $\zeta$ is a primitive $p$th root of unity. The usual Fourier transform and inverse are
\[
 \widehat{u}(\xi)=\sum_{x\in\F_q^h}u(x)\psi(x^{\mathsf T}\xi),\qquad
 u(x)=q^{-h}\sum_{\xi\in\F_q^h}\widehat{u}(\xi)\psi(-x^{\mathsf T}\xi).
\]
The identity $\psi(s+t)=\psi(s)\psi(t)$ gives $\widehat{u*v}=\widehat{u}\,\widehat{v}$. Applying one-dimensional transforms in each of the $h$ coordinates costs $O_q((h+1)q^h)$ operations, including the product and inverse. The next paragraph supplies a coefficient ring in which these formulas are exact.

\subsection{%
Exact coefficients by modular evaluation}
If the instance has $E$ support entries, each counting polynomial has degree at most $\min(m,n)$ and integer coefficients in $[0,q^E]$. It therefore suffices to compute modulo $L=q^{E+1}+1$: each coefficient is the unique integer in this interval with its computed residue. To carry out the Fourier transforms modulo $L$, we also need an element $\zeta$ satisfying $1+\zeta+\cdots+\zeta^{p-1}=0$. We use the ring
\[
 \mathcal A=(\mathbb Z/L\mathbb Z)[\zeta]/(1+\zeta+\cdots+\zeta^{p-1}).
\]
Powers of $q$ are invertible because $L$ is coprime to $p$. Fourier orthogonality still holds: a nonzero linear functional over $\F_p$ takes each value equally often, and $\sum_{j=0}^{p-1}\zeta^j=0$. Hence the join formulas and the companion subspace transforms apply over $\mathcal A$. Their outputs are the true counting coefficients modulo $L$, so taking least nonnegative residues recovers them exactly.

Because the defining polynomial is monic of degree $p-1$, each ring element has a unique expression $a_0+a_1\zeta+\cdots+a_{p-2}\zeta^{p-2}$ with coefficients modulo $L$. Each coefficient uses $O_q(E+1)$ bits, so ring operations and multiplication of the counting polynomials have polynomial bit cost. For arbitrary integer input tables of degree at most $d$ and coefficient magnitude at most $H$, a join sums over at most $\Nq(b)^2$ pairs of states. Each coefficient in a product sums at most $d+1$ terms of magnitude at most $H^2$, giving the bound
\[
 B=\Nq(b)^2(d+1)H^2.
\]%
Choosing $L>2B$ coprime to $p$ and taking centered residues proves the general bit bound in \cref{prop:join-cost} as well. A witness may be output by its support entries. Writing a dense matrix takes an additional $O(mn)$ time.

\subsection{The linear relation characterizes unrestricted continuations}
Two partial matrices on the same labeled boundary have equal ranks under every common continuation if and only if their pairs $(\rank A,R)$ agree.

By \cref{lem:boundary}, equal pairs $(\rank A,R)$ give equal ranks under every common continuation. To prove the converse, let the partial matrix occupy subgraph $1$ in \eqref{eq:continuation}, and take $W_2=0$ and $V_2=-I_c$. For any $H\le\F_q^{a+c}$, choose the rows of $[U_2\ A_2]$ to be a basis of the functionals vanishing on $H$. Projection onto $(x,x_2)$ then maps $\ker M$ onto $R\cap H$, with kernel $\ker A_1\cap\ker V_1$. Rank--nullity gives
\[
 \rank A_1+\dim R(0)+a+c-\dim(R\cap H).
\]
For two partial matrices with relations $R_1,R_2$, equality at $H=\{0\}$ first equates the constant terms. Taking $H=R_1$ gives $R_1\subseteq R_2$, and taking $H=R_2$ gives the reverse inclusion. Thus the relations agree, and then so do the interior ranks.

Every linear relation is realizable. Choose the rows of $U$ to be a basis of the functionals vanishing on $\dom R$, and the columns of $V$ to be a basis of $R(0)$. Let $A$ be the zero matrix with as many rows as $U$ and as many columns as $V$. Then $\ker U=\dom R$ and $\col V=R(0)$. For each basis vector $x$ of $\dom R$, choose $y$ with $(x,y)\in R$, and extend the map $x\mapsto y$ to a matrix $W$ on $\F_q^a$. These blocks give $R$ in \cref{lem:boundary}. This characterizes the information needed for arbitrary continuations. It is not a lower bound for all algorithms or for a fixed instance's restricted continuations.

\section{Circuit encodings and SAT reductions}\label{sec:lower}
We encode arithmetic circuits as fixed/free matrix-completion instances with a supplied path decomposition, then use this construction to reduce SAT while bounding the support width in terms of the number of Boolean variables. These constructions are unconditional. We give their conditional hardness consequences afterward. Since the constructed instances allow arbitrary fixed entries, these consequences concern matrix completion and do not give matching lower bounds for graph minrank.

The encoding uses the Schur-complement identity~%
\cite{MS74}%
:
\begin{equation}\label{eq:anchor}
 \rank%
\begin{pmatrix}I_r&U\\V&W\end{pmatrix}=r+\rank(W-VU).
\end{equation}
Thus rank at most $r$ means precisely $W=VU$.
Fixing an entry of $W$ checks a dot product, while leaving it free imposes
no condition. Arithmetic encodings by such rank constraints are
known~\cite{Shi16}. Our aim is to encode $v$ field inputs while keeping only $2\lceil\sqrt v\rceil$ row vertices in every bag. The other rows will be confined to individual circuits.

\begin{thm}[Arithmetic circuits at small width]\label{thm:compiler}
Let $T$ arithmetic circuits share $v\ge1$ inputs over $\F_q$.
Each circuit has at most $g$ gates of the forms
$c=ab$ and $c=\lambda a+\mu b+\nu$, with prescribed constants
$\lambda,\mu,\nu\in\F_q$. Arguments are inputs or earlier gates of that
circuit. Designated outputs must equal one.
Set $s=\lceil\sqrt v\rceil$. In polynomial time one can construct
a square fixed/free matrix whose rank-$r$ completions correspond
bijectively to satisfying input assignments, where
\begin{equation}\label{eq:compiler-width}
 r=s+4T,\qquad w\le2s+2g+4.
\end{equation}
The matrix contains a fixed $I_r$, and a support path decomposition
of width at most $w$ is supplied.
\end{thm}
\begin{proof}
We construct the matrix in~\eqref{eq:anchor}, with $r=s+4T$. We first store the inputs in $V$, then use sparse columns of $U$ and fixed entries of $W$ to enforce copies and gates. Finally, we give the path decomposition and count its bag size.
Thus $U$ has $r$ rows and $V$ has $r$ columns. Adding a row to $V$ also adds a row to $W$, and adding a column to $U$ also adds a column to $W$.
An index in $[r]$ labels a column of $V$, a row of $U$, and the
corresponding row and column of $I_r$. Use the first $s$ indices for
inputs and four further indices for each circuit. In $s$ input rows
of $V$, the first $s$ columns form an $s\times s$ block. Its first
$v$ positions are free entries storing the inputs, and unused positions are zero.

\paragraph{Four coordinates per circuit.}
Write $e,p,\sigma,\tau$ for the four indices assigned to the current circuit.
For each gate with output $c$, add a value row $\rho_c$ and a checking
row $\rho$ to $V$. On these four coordinates, set
\[
 \rho_c=(c,1,1,0),\qquad \rho=(0,1,\gamma_a,\gamma_c),
\]
where $c,\gamma_a,\gamma_c$ are free entries.
In every input row, put ones at $p,\sigma$ for every circuit.
All remaining entries of $V$ are zero.
Each input or gate value $x$ now has a specified position
$V_{\rho_x,e_x}=x$: $e_x$ is shared for an input and equals $e$ for
a gate value of the current circuit.

\paragraph{Copying a value.}
To copy $x$ into a free slot $\gamma$ of $\rho$, at $\sigma$ or $\tau$,
add a $U$ column with entries $(1,t,1)$ at
$(e_x,p,\text{slot})$, with a fresh free entry $t\in\F_q$ and all other entries zero.
These three coordinates are distinct. Prescribe the two entries of
$W$ on rows $\rho_x,\rho$ by
\[
 \begin{pmatrix}x&1&\varepsilon\\0&1&\gamma\end{pmatrix}
 \begin{pmatrix}1\\t\\1\end{pmatrix}
 =\begin{pmatrix}\varepsilon\\0\end{pmatrix}
 \quad\Longleftrightarrow\quad
 t=-x,\quad\gamma=x,
\]
where $\varepsilon=1$ for slot $\sigma$ and $0$ for slot $\tau$.
Two such columns copy $a$ into $\gamma_a$ and $c$ into $\gamma_c$.

\paragraph{Checking a gate.}
On coordinates $(e_b,p,\sigma,\tau)$ we now have
$\rho_b=(b,1,1,0)$ and $\rho=(0,1,a,c)$.
Add the indicated column of $U$, with a fresh free entry $t$. The last
table column gives its two prescribed entries in $W$, on rows $\rho_b,\rho$:
\[
\begin{array}{c|c|c}
 \text{gate}&\text{column of }U&\text{fixed entries of }W\\ \hline
 c=ab&(-1,0,t,-1)^{\mathsf T}&(0,0)^{\mathsf T}\\[2pt]
 c=\lambda a+\mu b+\nu&(-\mu,t,\lambda,-1)^{\mathsf T}
    &(\lambda,-\nu)^{\mathsf T}
\end{array}\]
The first dot product forces $t=b$ in the first case and $t=\mu b$
in the second. The other dot product is exactly the gate equation.
Zero coefficients allow constants and gates with one input.
To require output $o=1$, add a $U$ column whose only nonzero entry
is $1$ at $e_o$, and prescribe its $W$ entry on row $\rho_o$ to be $1$.
Each use of a value adds columns, so values may be read repeatedly.

\paragraph{No other constraints.}
Every added column belongs to one circuit. Set its entries in $U$
outside the specified positions to zero. In $W$, leave its entries on the input rows and that
circuit's rows free, except for the prescribed tests, and fix all entries
on other circuits' rows to zero. These zeros agree with $VU$, since
another circuit's rows use only its four assigned indices.
Now $W=VU$ forces precisely the copies, gates, and designated outputs.
Conversely, satisfying inputs determine all gate values in circuit
order, the copied entries $\gamma_a,\gamma_c$, and every auxiliary entry $t$. They then determine every
free entry of $W$. Hence the completion exists uniquely and has rank $r$.

\paragraph{Counting the bag size.}
We describe a path decomposition of the support graph, so rows and columns
below mean their corresponding vertices. Keep the $s$ input rows and the $s$ identity-block rows corresponding
to shared coordinates in every bag. Process the shared identity
columns one at a time. For each circuit, also keep its four
identity-block rows and its at most $2g$ value and checking rows.
Process its identity columns and added columns one at a time, then
remove these local rows. Each column is processed in a bag containing all its neighbors,
and the bags containing each row form an interval. The largest bag has
at most $2s+4+2g+1$ vertices, giving width $2s+2g+4$.
Finally, make the matrix square by adding isolated zero rows or columns
and appending their singleton bags at one end of the path.
\end{proof}

\paragraph{A SAT reduction preserving the width bound.}
Fix a clause width $d$ and a positive integer $\ell$, and put $B=\lfloor\ell\log_2q\rfloor$.
Encode each $B$-bit string by a distinct element of $\F_q^\ell$,
which is possible because $2^B\le q^\ell$.
An $N$-variable Boolean formula then uses
$v=\ell\lceil N/B\rceil$ field inputs.
A validity test for each block requires membership in this set of encoded strings, with the last block using only its actual number of bits.
A clause of width at most $d$ depends on at most $d\ell$ field inputs.
Each validity or clause test is a predicate on a constant number of
field elements when $q,\ell,d$ are fixed.

Every such predicate has a constant-size arithmetic circuit. Indeed,
for $D\subseteq\F_q^t$ and $x=(x_1,\ldots,x_t)$, the polynomial
\[
 P_D(x)=\sum_{a\in D}\prod_{j=1}^t
 \bigl(1-(x_j-a_j)^{q-1}\bigr)
\]
equals one on $D$ and zero outside $D$, since each factor tests $x_j=a_j$.
Apply Theorem~\ref{thm:compiler} with one circuit per test and require
each output to equal one. Satisfying Boolean assignments correspond bijectively to rank-$r$ completions, and
\begin{equation}\label{eq:packed-width}
 w^2\le4v+O_{q,\ell,d}(\sqrt v)
 =\frac{4\ell}{B}N+O_{q,\ell,d}(\sqrt N).
\end{equation}
After duplicate clauses are removed, the constructed matrix and its supplied
decomposition have size polynomial in $N$ for every fixed $d$.

\subsection{Conditional hardness consequences}
Here SETH asserts that for every $\delta>0$, some fixed clause width $d$ rules out a $2^{(1-\delta)N}\poly(N)$ algorithm for $d$-SAT~\cite{IP01}.

\begin{thm}[Conditional lower bound]\label{thm:lower}
Assume SETH. For every fixed finite field $\F_q$ and every $0<\varepsilon<1/4$, no deterministic algorithm decides whether an $n\times n$ matrix whose entries are each fixed or unrestricted has a completion of rank at most a given $r$ in time
\[
 q^{(1/4-\varepsilon)w^2}\poly(n),
\]
even when a width-$w$ path decomposition of its support graph is supplied.
\end{thm}

\begin{proof}
Suppose such an algorithm exists. Apply the SAT reduction above, choosing $\ell$ below independently of $d$.
The algorithm would then run in $q^{(1/4-\varepsilon)w^2}\poly(N)$
time, whose base-two exponent is
\[
 (1-4\varepsilon)\frac{\ell\log_2q}{\lfloor\ell\log_2q\rfloor}N
 +O_{q,\ell,d,\varepsilon}(\sqrt N).
\]
Since $\ell\log_2q/\lfloor\ell\log_2q\rfloor\to1$, choose $\ell$,
independently of $d$, so that the leading coefficient is below
$1-2\varepsilon$. For every fixed $d$, the resulting running
time is at most $2^{(1-\varepsilon)N}$ for all sufficiently large $N$.
The same exponential saving for every clause width contradicts SETH~\cite{IP01}.
\end{proof}

\subsection{An ETH lower bound with a small target rank}\label{app:eth}
The SETH reduction permits a target rank larger than the support width. A weaker lower bound holds when the target is at most the actual treewidth. Here ETH asserts that 3-SAT on $N$ variables has no $2^{o(N)}\poly(N)$-time algorithm.

\begin{cor}
Assume ETH. There is no deterministic $q^{o(w^2)}\poly(n)$ algorithm deciding fixed/free completion of $n\times n$ matrices, even with a width-$w$ support path decomposition supplied and target rank at most the actual support treewidth.
\end{cor}
\begin{proof}
By sparsification~\cite{IPZ01}, it suffices to reduce 3-SAT with $N$ variables and $O(N)$ clauses. The conditions that a variable is Boolean and a clause is satisfied are expressed over every field by
\[
 1+x-x^2=1,\qquad
 1-(1-L_1)(1-L_2)(1-L_3)=1,
\]
where each $L_i$ is the value $x$ or $1-x$ of its literal. The first equality requires $x(x-1)=0$, and the second excludes an all-false clause. Each test has constant circuit size. Put $s=\lceil\sqrt N\rceil$, and group at most $s$ tests per circuit, allowing several designated outputs. Then $T=O(s)$ and $g=O(s)$, so \cref{thm:compiler} gives target $r=s+4T=O(s)$ and width $O(s)$.

Take the direct sum with a fixed all-ones $(r+1)\times(r+1)$ matrix and raise the target to $r+1$. Ranks add across diagonal blocks, so feasibility is preserved. The new block has support $K_{r+1,r+1}$, whose treewidth is $r+1$: keeping all row vertices and one column vertex gives the upper bound, and a $K_{r+2}$ minor gives the lower bound. To obtain the minor, contract $r$ disjoint edges and keep the two unmatched endpoints. Concatenating the two path decompositions gives width $O(s)$, while the actual treewidth is at least the new target. The claimed algorithm would solve sparse 3-SAT in $2^{o(N)}$ time.
\end{proof}

\section{Further graph consequences}\label{app:graphs}
\subsection{Index codes}
We recall the minrank characterization of scalar linear index coding~\cite{BBJK11}.
Let $G$ be the directed knowledge graph, viewing each undirected edge as two opposite arcs. The messages form a vector $x\in\F_q^n$, where receiver $i$ knows $x_j$ whenever $(i,j)\in E(G)$ and wants $x_i$.
Let $M$ be a normalized fitting matrix of rank $r$, and factor $M=AB$, where
$B$ has $r$ rows. Broadcast $Bx$. Receiver $i$ computes $A_i^{\mathsf T}(Bx)=(Mx)_i$ and uses
\[
 (Mx)_i=x_i+\sum_{j:\,(i,j)\in E(G)}M_{ij}x_j
\]
to recover $x_i$. Conversely, suppose a scalar linear code broadcasts $Bx$.
The decoding equation for receiver $i$ expresses $x_i$ as a linear combination
of the broadcast symbols and its side information. Moving the latter terms
to the left gives a normalized fitting row in $\row B$. These rows form a
fitting matrix of rank at most the broadcast length. This proves the equality.

\subsection{A decomposition of the complement}%
\label{app:complement}
\begin{proof}[Proof of \cref{thm:complement}]
A matrix $M$ has rank at most $r$ exactly when it can be written as $M=AB$ with $A\in\F_q^{n\times r}$ and $B\in\F_q^{r\times n}$. Let $a_i$ be row $i$ of $A$ and $b_i$ column $i$ of $B$. Since $M_{ij}=a_ib_j$, the normalized fitting conditions are
\begin{equation}\label{eq:complement-csp}
 a_ib_i=1,\qquad a_ib_j=a_jb_i=0\quad(ij\in E(\overline G)).
\end{equation}
Each constraint involves one vertex or two adjacent vertices of $\overline G$, so a tree decomposition of $\overline G$ can process them locally. Replacing $(A,B)$ by $(AT^{-1},TB)$ for an invertible $r\times r$ matrix $T$ leaves every product $a_ib_j$ unchanged. We therefore group assignments related by such a change of basis.

For a $k$-vertex bag, collect its rows and columns in $A_B\in\F_q^{k\times r}$ and $B_B\in\F_q^{r\times k}$. For fixed $r$, two such pairs are related by a change of basis exactly when they have the same three objects
\[
 P=\col A_B,\qquad K=\ker B_B,\qquad C=A_BB_B.
\]
Here $P$ is the set of possible products $A_Bv$, $K$ records the linear dependencies among the columns of $B_B$, and $C$ contains the entries of the fitting matrix on the bag. Put $s=\dim P$, $t=k-\dim K$, and $c=\rank C$. A pair of matrices $A_B,B_B$ with these three objects exists exactly when
\[
 \col C\subseteq P,\quad K\subseteq\ker C,
 \quad r\ge\mu:=s+t-c.
\]
The two inclusions follow from $C=A_BB_B$, and the dimension bound follows from $t-c=\dim(\ker A_B\cap\operatorname{im}B_B)\le r-s$. Conversely, identify $\operatorname{im}B_B$ with $\F_q^k/K$. On this subspace, $A_B$ is determined by $A_B(B_Bx)=Cx$. Extend a basis of $\operatorname{im}B_B$ by $s-c$ vectors whose images under $A_B$ form a basis of a complement of $\col C$ in $P$, then by $r-\mu$ vectors in $\ker A_B$. Choosing these bases by Gaussian elimination gives a normal form determined by the triple and $r$. Thus the three objects specify the bag assignment up to a change of basis, as claimed.

For fixed $P,K$, the possible matrices $C$ are the linear maps from the $t$-dimensional quotient $\F_q^k/K$ to the $s$-dimensional space $P$, so there are $q^{st}$ choices. Thus there are $\sum_{P,K}q^{st}=\Nq(2k)$ triples by \eqref{eq:conservation}, taking $D=P$ and letting $L$ be the row vectors vanishing on $K$. Each triple can be enumerated in polynomial time. To forget a bag vertex, project $P$ onto the remaining coordinates, restrict $K$ to vectors that are zero at the forgotten coordinate and delete that coordinate, and delete the corresponding row and column of $C$.

At each bag store, for every triple, the %
smallest dimension $r$ in which its vectors extend to an assignment satisfying all constraints in the processed subtree, or $\infty$ if none exists. The constraints within the bag can be checked directly in $C$, and the empty leaf has value zero. At an introduce node, take the maximum of the dimension $\mu$ required by the parent triple and the child's value for its restriction. At a forget node, minimize over child triples that restrict to the given parent triple. At a join, take the maximum of the two child values for the same triple.

These rules follow from the freedom to change basis. Pad the chosen assignments with zero coordinates until they have the same required dimension. Since their triples agree on the common bag, a change of basis makes their bag vectors agree. We can then combine the assignments, because no constraint connects forgotten vertices across a join, or an introduced vertex to forgotten vertices. Conversely, any assignment to the parent subtree restricts to child assignments in at most the same dimension, giving the matching lower bounds on the stored values.

At the empty root, the stored value is the smallest $r$ admitting a factorization $M=AB$ of a fitting matrix, hence the minrank. Keeping the chosen child states and basis changes recovers $A,B$ and the fitting matrix $M$. Each transition uses polynomial time per triple, and $\Nq(2k)=\Theta_q(q^{k^2})$ for $k\le w+1$, giving the stated running time.
\end{proof}

\section{Recovering a fitting matrix from kernel equations}\label{sec:sampling}
The algorithm in this appendix is randomized and is inspired by the
classical ``\emph{kernel attack}'' on the cryptographic minrank
problem~\cite{GC00}.
Given a target rank $r$, a direct version of this approach guesses an $(n-r)$-dimensional subspace of
the kernel and solves for a fitting matrix annihilating it.
On feasible instances, this takes expected time
$q^{r(n-r)}\poly(n)$.
Fewer sampled kernel vectors suffice when %
they determine a basis for the unknown row space. Once these basis rows have been recovered, the remaining fitting rows can be found in their span by Gaussian elimination. We also make each new sample annihilate the rows already recovered, improving the chance that it lies in the true kernel.

More formally, our recovery guarantee assumes a fitting matrix $M^*$ with \emph{uniquely identifiable basis rows}: its row space has a basis  %
of rows $M_i^*$, each the unique vector in $\row M^*$ satisfying the normalized fitting constraints for vertex $i$.

\begin{thm}[Faster recovery from identifiable kernel equations]\label{thm:kernel}
Suppose $G$ admits a normalized rank-$r$ fitting matrix with uniquely identifiable basis rows indexed by $J$.
Given only $G$, $\F_q$, and $r$, a randomized algorithm finds a normalized fitting matrix of rank at most $r$ in expected time
\begin{equation}\label{eq:kernel-time}
 q^{\min\{r(n-r),\,\sum_{i\in J}\deg_G(i)+2r\}}\poly(n).
\end{equation}
In particular, for maximum degree $d=\deg(G)$ the time is
$q^{r\min\{n-r,d+2\}}\poly(n)$, compared to $q^{r(n-r)}\poly(n)$ for the classical kernel-sampling method.
\end{thm}

Here $r$ is the target rank, so the hypothesis necessarily
requires $r\ge\minrank_{\F_q}(G)$, and the output is optimal when
$r=\minrank_{\F_q}(G)$.
The algorithm needs neither the witness $M^*$ nor its row basis.

A useful sufficient condition is
$\alpha(G)=\minrank_{\F_q}(G)=r$:
an independent set of size $r$ supplies the required row basis.
The algorithm does not need this independent set as input.
\Cref{prop:closure} gives a more general version allowing rows to be determined modulo
the span already recovered.

\subsection{Sampling kernel equations}\label{subsec:sampling-overview}
Let $M$ be a variable matrix with ones on the diagonal, an independent variable at each directed edge position, and zeros elsewhere. Thus $M$ has $2|E(G)|$ free entries. Fix an unknown normalized rank-$r$ fitting matrix $M^*$. A uniformly sampled vector lies in $\ker M^*$ with probability $q^{-r}$. Sampling $s$ vectors independently as the columns of $X\in\F_q^{n\times s}$ therefore gives
\[
  \Pr[M^*X=0]=q^{-rs}.
\]
For the sampled $X$, the equation $MX=0$ is a system of $ns$ linear equations in the free entries of $M$. On the event $M^*X=0$, it has the desired solution $M^*$, though other solutions may have larger rank.

The classical kernel attack~%
\cite{GC00} %
chooses the number of samples by comparing the numbers of equations and variables. Here this suggests $s=\lceil 2|E(G)|/n\rceil$. If the resulting equations determine all free entries uniquely, their solution on the event $M^*X=0$ is indeed $M^*$. For graph minrank, however, the equations separate by row: row $i$ has $d_i=\deg_G(i)$ unknowns and only $s$ equations. A row with $d_i>s$ remains underdetermined even when the total equation count is large enough.

A guarantee for every graph follows by taking $s=n-r$ independent columns. Every solution of $MX=0$ then satisfies
\[
 \col X\subseteq\ker M,\qquad
 \rank M\le n-\rank X=r.
\]
Thus any solution has the required rank, even when the equations do not determine it uniquely.

\begin{algorithm}[H]

\caption{One trial of kernel sampling}\label{alg:kernel-attack}
\KwIn{Graph $G$ on $[n]$, field $\F_q$, and target rank $r$.}
\KwOut{A normalized fitting matrix of rank at most $r$, or \Inconclusive.}
Sample $X\in\F_q^{n\times(n-r)}$ uniformly among matrices with independent columns\;
Solve the linear system $MX=0$ for the free entries of $M$\;
\If{the system is inconsistent}{\Return{\Inconclusive}}
\Return{any solution $M$}

\end{algorithm}

Requiring independence changes the success probability by only a constant factor depending on $q$, giving expected time $q^{r(n-r)}\poly(n)$. Fewer samples can suffice if they determine the rows needed to construct a low-rank fitting matrix.

Each trial returns a verified fitting matrix or \Inconclusive. The expected-time bounds concern yes-instances.

\subsection{Recover the row space}
Recall that $e_i\in\F_q^n$ is the $i$th unit vector and that
\[
 E_i=\{x\in\F_q^n:x_j=0\text{ whenever }ij\notin E(G)\},\qquad
 d_i=\dim E_i=\deg_G(i).
\]
The possible normalized fitting rows at position $i$ are exactly $e_i+E_i$. Fix a normalized fitting matrix $M^*$ with row space $\mathcal{U}$. Then
\begin{equation}\label{eq:row-identifiability}
 (e_i+E_i)\cap \mathcal{U}=M_i^*+(\mathcal{U}\cap E_i).
\end{equation}
The vectors orthogonal to every vector of $\ker M^*$ form $\mathcal{U}$, so even all the true kernel equations leave precisely the choices in \eqref{eq:row-identifiability}. They determine row $i$ uniquely exactly when $\mathcal{U}\cap E_i=\{0\}$, which is the condition in \cref{thm:kernel}.

For $t$ samples stored as the columns of $X\in\F_q^{n\times t}$, Gaussian elimination gives the possible fitting rows at position $i$ as
\[
 a_i+\mathcal{V}_i=\{x\in e_i+E_i:X^{\mathsf T}x=0\},\qquad
 \mathcal{V}_i=E_i\cap\ker X^{\mathsf T},
\]
or reports that the set is empty. Let $\mathcal{B}$ be the span of the rows already recovered. When $\mathcal{V}_i\subseteq \mathcal{B}$, any two rows in $a_i+\mathcal{V}_i$ differ by a vector of $\mathcal{B}$, so they give the same enlarged span $\Span(\mathcal{B},a_i)$. We may therefore add any one solution $a_i$. Starting from $\mathcal{B}=\{0\}$ recovers all uniquely determined rows, and each enlargement of $\mathcal{B}$ may allow more rows to be added. We repeat until no further row can be added, then sample the next vector $\xi$ from $\mathcal{B}^\perp$, so the equation $\xi^{\mathsf T}x=0$ holds for every recovered row $x$. If $\mathcal{B}\subseteq\row M^*$, a uniform vector of $\mathcal{B}^\perp$ lies in $\ker M^*$ with probability
\[
 q^{-(r-\dim \mathcal{B})},
\]
which improves as more rows are recovered. The algorithm also keeps the samples independent, and \cref{prop:closure} accounts for this restriction.

\begin{algorithm}[H]

\caption{One adaptive trial of recovery from kernel equations}\label{alg:row-recovery}
\KwIn{Graph $G$ on $[n]$, field $\F_q$, target $1\le r\le n$.}
\KwOut{A normalized fitting matrix of rank at most $r$, or \Inconclusive.}
$k\gets n-r$, $X\gets$ the empty sample matrix, $\mathcal{B}\gets\{0\}$\;
\For{$t=0,\ldots,k$}{
 \ForEach{$i\in[n]$}{
  Solve $a_i+\mathcal{V}_i=\{x\in e_i+E_i:X^{\mathsf T}x=0\}$\;
  \If{the set is empty}{\Return{\Inconclusive}}
 }
 \While{some $i$ has $\mathcal{V}_i\subseteq \mathcal{B}$ and $a_i\notin \mathcal{B}$}{
  $\mathcal{B}\gets\Span(\mathcal{B},a_i)$\;
  \If{$\dim \mathcal{B}>r$}{\Return{\Inconclusive}}
 }
 \If{$t=k$}{\Return{the matrix with rows $a_i^{\mathsf T}$}}
 Sample $\xi$ uniformly from $\mathcal{B}^\perp\setminus\col X$ and append it as a column of $X$\;
}

\end{algorithm}

The columns of $X$ remain linearly independent, and every vector in $\mathcal{B}$ is orthogonal to them. When a sample is requested, $t<k\le n-\dim \mathcal{B}$, so at most a $1/q$ fraction of the vectors in $\mathcal{B}^\perp$ lie in $\col X$. Rejection sampling therefore takes a constant expected number of attempts. Every returned matrix fits $G$ and satisfies $MX=0$ with $\rank X=k=n-r$, hence has rank at most $r$. Each trial uses at most $n$ samples and $r+1$ additions to $\mathcal{B}$, with polynomial time per step, so it takes expected polynomial time. For $n=0$, the algorithm returns the empty matrix.

\subsection{How many equations suffice?}
\begin{prop}[Adaptive recovery]\label{prop:closure}
Let $M^*$ be a normalized rank-$r$ fitting matrix with row space $\mathcal{U}$.
Repeated trials find a witness in expected time $q^{r(n-r)}\poly(n)$.
If $\mathcal{U}$ has a basis of uniquely identifiable rows indexed by $J$, the time is
\begin{equation}\label{eq:adaptive-degree-sum}
 q^{\min\{r(n-r),\,\sum_{i\in J}d_i+C_qr\}}\poly(n),
 \qquad C_q=\frac{q}{(q-1)^2}\le2.
\end{equation}
More generally, suppose an ordered row basis satisfies
\begin{equation}\label{eq:closure-order}
 \mathcal{U}\cap E_{i_j}\subseteq\Span\{M^*_{i_1},\ldots,M^*_{i_{j-1}}\}
 \qquad(1\le j\le r).
\end{equation}
Then the expected time is
$q^{r\min\{n-r,d+\lceil\log_q(2r)\rceil\}}\poly(n)$, where
$d=\max_j(d_{i_j}-\dim(\mathcal{U}\cap E_{i_j}))$.
The algorithm needs neither the witness nor the basis order.
\end{prop}
\begin{proof}
If $k=n-r=0$, any fitting matrix has rank at most $r$, so assume $k>0$. Make the choices of affine representatives $a_i$ and the order of adding eligible rows deterministic. For comparison, consider an ideal experiment that samples a uniformly random ordered basis of $K=\ker M^*=\mathcal{U}^\perp$ and applies the same row-recovery rule. Every set $a_i+\mathcal{V}_i$ then contains $M_i^*$, and the recovered span stays inside $\mathcal{U}$: whenever $\mathcal{V}_i\subseteq \mathcal{B}\subseteq \mathcal{U}$, we have $a_i\in M_i^*+\mathcal{V}_i\subseteq \mathcal{U}$. Thus no trial with such a sample sequence rejects.

Write $b_t=\dim \mathcal{B}$ after the recovery loop with $t$ samples. Given a sequence of $t$ samples from the ideal experiment, the algorithm chooses its next vector from the $q^{n-b_t}-q^t$ vectors in $\mathcal{B}^\perp\setminus\col X$, whereas the ideal experiment chooses from the $q^k-q^t$ vectors in $K\setminus\col X$. For any one of the latter vectors, the ratio of its probability under the algorithm to its probability in the ideal experiment is
\[
 \frac{q^k-q^t}{q^{n-b_t}-q^t}
 =q^{-(r-b_t)}\frac{1-q^{t-k}}{1-q^{t-(n-b_t)}}.
\]
Multiplying these ratios over all $k$ samples shows that the algorithm generates any complete sequence from the ideal experiment with at least $\tfrac14q^{-A}$ times its ideal probability, where
\[
 A=\sum_{t=0}^{k-1}(r-b_t).
\]
The factor $1/4$ follows from $\prod_{j=1}^k(1-q^{-j})\ge1/4$. The sum $A$ records how many dimensions of the row space remain unrecovered over the sampling steps. Since every sequence from the ideal experiment leads to success, summing its probability under the algorithm and using convexity gives
\begin{equation}\label{eq:adaptive-success}
 \Pr[\text{success}]\ge\tfrac14\mathbb E[q^{-A}]
 \ge\tfrac14q^{-\mathbb E A}.
\end{equation}
Both expectations are over the ideal experiment. The bound $A\le rk$ already gives the running time $q^{r(n-r)}\poly(n)$. To obtain the stronger bound, we estimate how quickly the basis rows are recovered.

Let $\mathcal{V}_{i,t}$ denote the space $\mathcal{V}_i$ after $t$ samples in the ideal experiment. If $\mathcal{V}_{i,t}=\{0\}$ for an identifiable basis row $i$, the recovery loop places $M_i^*$ in $\mathcal{B}$. These basis rows are independent, so $r-b_t$ is at most the number of basis rows still ambiguous. Each nonzero vector of $E_i$ defines a nonzero linear functional on $K$, because $E_i\cap \mathcal{U}=\{0\}$. The first $t$ samples span a uniformly random $t$-dimensional subspace of $K$, so a given nonzero functional vanishes on it with probability $(q^{k-t}-1)/(q^k-1)\le q^{-t}$. Scalar multiples give the same vanishing event, so a union bound over the $(q^{d_i}-1)/(q-1)$ one-dimensional subspaces of $E_i$ gives
\[
 \Pr[\mathcal{V}_{i,t}\ne\{0\}]\le
 \min\left\{1,\frac{q^{d_i}-1}{(q-1)q^t}\right\}.
\]
Bounding the first $d_i$ terms by one and summing the geometric tail yields
\[
 \mathbb E A\le\sum_{i\in J}\sum_{t=0}^{k-1}\Pr[\mathcal{V}_{i,t}\ne\{0\}]
 \le\sum_{i\in J}(d_i+C_q).
\]
Together with \eqref{eq:adaptive-success}, this proves \eqref{eq:adaptive-degree-sum}.

For the ordered-basis condition \eqref{eq:closure-order}, the vectors in $\mathcal{U}\cap E_i$ satisfy every true kernel equation. We therefore apply the same argument to the quotient $E_i/(\mathcal{U}\cap E_i)$: each nonzero coset defines a nonzero functional on $K$. After $m$ samples in the ideal experiment, the

probability that some basis row still has $\mathcal{V}_{i_j,m}\ne \mathcal{U}\cap E_{i_j}$ is at most
\[
 \sum_{j=1}^r
 \frac{q^{d_{i_j}-\dim(\mathcal{U}\cap E_{i_j})}-1}{(q-1)q^m}
 \le rq^{d-m}.
\]

If $\mathcal{V}_{i_j,m}=\mathcal{U}\cap E_{i_j}$ for every basis row, the recovered span contains the entire ordered basis. Indeed, once $\mathcal{B}$ contains the first $j-1$ basis rows, \eqref{eq:closure-order} gives $\mathcal{V}_{i_j,m}\subseteq \mathcal{B}$. Since $a_{i_j}-M^*_{i_j}\in \mathcal{V}_{i_j,m}$, either $M^*_{i_j}$ already lies in $\mathcal{B}$ or $a_{i_j}$ is eligible to be added and brings it into the span. Thus $\mathcal{B}=\mathcal{U}$ after at most $m$ samples, and $A\le rm$ because $b_t=r$ thereafter. For $m=d+\lceil\log_q(2r)\rceil<k$, this event has ideal probability at least $1/2$, so the same comparison of sample probabilities gives success probability at least

$q^{-rm}/8$. If $m\ge k$, the bound $q^{r(n-r)}\poly(n)$ suffices.
\end{proof}

Since $C_q\le2$, the bound \eqref{eq:adaptive-degree-sum} proves \cref{thm:kernel}. An independent set $J$ of size $r=\rank M^*$ certifies its hypothesis: $M^*[J,J]=I_r$, so the rows $M_i^*$ indexed by $J$ form a basis of $\mathcal{U}$, and restriction to $J$ is injective on $\mathcal{U}$. Every vector of $E_i$, for $i\in J$, vanishes on $J$, giving $\mathcal{U}\cap E_i=\{0\}$. Thus the condition holds whenever $\alpha(G)=\minrank_{\F_q}(G)=r$. The ordered-basis condition also permits nonzero ambiguity once earlier rows span it. We do not assume that every graph has an optimal fitting matrix with this property.

\label{page:nonreference-end}
\bigskip
\printbibliography

\section*{AI methodology statement}
The mathematical results were supplied by the authors. Large language models assisted with earlier versions of the manuscript. OpenAI ChatGPT and Codex assisted with exposition throughout the paper, proof reformulation and algebraic checks in \cref{sec:overview,sec:dp,sec:join,sec:lower,app:complement,sec:sampling}. The human authors are responsible for the mathematical claims, references, and final submission.

\end{document}